%% file: main.tex
\documentclass[10pt,conference]{IEEEtran}
\IEEEoverridecommandlockouts

\usepackage{cite}
\usepackage{amsmath,amssymb,amsfonts}
\usepackage{algorithmic}
\usepackage{graphicx}
\usepackage{textcomp}
\usepackage{xcolor}
\def\BibTeX{{\rm B\kern-.05em{\sc i\kern-.025em b}\kern-.08em
    T\kern-.1667em\lower.7ex\hbox{E}\kern-.125emX}}
    
\NewDocumentCommand\mybox{+m}%
{

\noindent\fbox{
\parbox{0.96\textwidth}{
#1
}}}%

\newcommand{\secref}[1]{Section~\ref{sec:#1}}
\newcommand{\tabref}[1]{Table~\ref{tab:#1}}
\newcommand{\secsref}[2]{Sections~\ref{sec:#1}-\ref{sec:#2}}

\newcommand{\figref}[1]{Fig.~\ref{fig:#1}}

\colorlet{lightgrey}{lightgray}
\usepackage{color,soul}
\usepackage{xcolor}

\usepackage{tikz}
\usepackage[most]{tcolorbox}
\newtcolorbox{answerbox}{
    colback=gray!10,
    colframe=gray!60,
    boxrule=0.5pt,
    arc=2mm,
    left=6pt,
    right=6pt,
    top=6pt,
    bottom=6pt,
    width=\linewidth
}

\usepackage{multirow}
\usepackage{graphicx}
\usepackage{subcaption}
\usepackage{dblfloatfix}
\usepackage{url}
\usepackage{subcaption}

\begin{document}

\title{When Labels Are Scarce: Rethinking GitHub Issue Classification}

\author{\IEEEauthorblockN{Yasaman Abedini}
\IEEEauthorblockA{\textit{Department of Computer Engineering} \\
\textit{Sharif University of Technology}\\
Tehran, Iran \\
y.abedini14@sharif.edu}
\and
\IEEEauthorblockN{Shahab Hosseini Moghaddam}
\IEEEauthorblockA{\textit{Department of Computer Engineering} \\
\textit{Sharif University of Technology}\\
Tehran, Iran \\
sh.hossseini@sharif.edu}
\and
\IEEEauthorblockN{Mohammad Mahdi Akbar}
\IEEEauthorblockA{\textit{Department of Computer Engineering} \\
\textit{Sharif University of Technology}\\
Tehran, Iran \\
mohammadmahdi.akbar@sharif.edu}
\and
\IEEEauthorblockN{Leila Sadat Alavi Tabatabaie}
\IEEEauthorblockA{\textit{Department of Computer Engineering} \\
\textit{Sharif University of Technology}\\
Tehran, Iran \\
leila.alavi98@sharif.edu}
}

\maketitle

\begin{abstract}

\input{sections/abstract}

\end{abstract}



\input{sections/introduction}

\input{sections/related-work}

\input{sections/methodology}

\input{sections/experimental-setting}

\input{sections/results}

\input{sections/discussion}

\input{sections/threats}

\input{sections/conclusion}


\bibliographystyle{IEEEtran}
\bibliography{main}

\end{document}

%% file: sections/abstract.tex
Automatically classifying GitHub issues can support issue triage and software project management. However, the effectiveness of issue classifiers can degrade when models are applied across repositories, where issue terminology, and reporting practices may differ. Despite its practical importance, the effect of repository shift and the effectiveness of strategies to mitigate it have received limited attention.
In this paper, we conduct a comprehensive three-phase empirical study of GitHub issue classification across four practical repository scenarios. First, we quantify the impact of repository shift on fine-tuned classifiers and examine differences across repositories and issue types. Second, we investigate whether training-data scaling and LLM-based prompting can mitigate the observed performance degradation. Finally, we evaluate heterogeneous ensembles that combine probability-based signals from fine-tuned models with semantic predictions from an LLM, comparing voting and meta-learning strategies.
Our results show that repository shift substantially reduces classification performance, with F1 decreasing by 11.8--15.6\% across repository-level comparisons and by up to 25.1\% for the Question class. Neither data scaling nor LLM-based prompting consistently eliminates this degradation. In contrast, heterogeneous ensembles partially mitigate the effect of repository shift, with meta-learning improving F1 by 1.5--5.9\% over the corresponding baseline configurations. Error analysis further shows that the ensemble benefits from complementary model predictions, particularly when multiple base models correctly classify an issue. These findings highlight the potential of heterogeneous ensembles to improve robustness while also showing that repository shift remains a persistent challenge.

%% file: sections/introduction.tex
\section{Introduction}
\label{sec:introduction}
GitHub issues are an important source of information for software maintenance and evolution, capturing bug reports and feature requests. Automatically classifying them can support the organization and management of issue repositories~\cite{Kallis2021,Nikeghbal2023,Novielli_ist}. However, issue classification remains challenging in practice because many GitHub issues are unlabeled~\cite{Wang_2022}. Manual labeling is labor-intensive, error-prone, and time-consuming~\cite{Novielli_ist}. Label scarcity is a key challenge, particularly regarding whether models can generalize across repositories. We refer to this challenge as \emph{repository shift}: the distribution of issue reports can vary across repositories, with differences in vocabulary, reporting conventions, and issue-type distributions. Consequently, a classifier trained on one repository may not generalize reliably to another, especially when the target repository has few or no labeled examples. 

Prior work has explored capable text classification techniques, ranging from traditional machine learning methods to pretrained language models and, more recently, LLMs~\cite{Antoniol2008,ticket_tagger,Izadi2022CatIss,Colavito2024Leveraging}. Although prior studies investigated automated issue classification~\cite{Colavito,Ebrahim2024FewShot}, cross-repository generalization has received comparatively little attention. Laiq et al.~\cite{Laiq2026Mapping} recently identified generalizability across repositories as an underexplored aspect of issue report classification research, highlighting the need for more direct investigation of this problem. These results motivate us to systematically examine the effect of repository shift on issue classification performance.

Additionally, fine-tuned encoders such as RoBERTa and SetFit learn task-specific statistical patterns from labeled issue reports, whereas LLMs can infer issue types from broader semantic and linguistic context via prompting. These complementary signals motivate ensemble learning, which is widely used to combine heterogeneous predictive information~\cite{Mienye,Zhou2025}. Recent work has also explored aggregating predictions from multiple LLMs for issue classification~\cite{DeVito2026TOSEM}. However, this approach primarily combine decisions from generative models, leaving the potential of combining fine-tuned classifiers with LLM-based semantic predictions underexplored. We therefore investigate a heterogeneous ensemble that combines probability distributions from RoBERTa and SetFit with an LLM prediction and compare simple voting with a learned meta-learner. This design enables us to examine both the effectiveness of heterogeneous ensembles and the contribution of their individual components under different repository conditions.

In this paper, we conduct a systematic, three-phase empirical study using the 3K issue benchmark introduced in the NLBSE'24 challenge~\cite{nlbse24}. In the first phase, we systematically examine the impact of repository shift on issue classification by comparing Intra-Repository, Cross-Repository, and LORO scenarios. In the second phase, we investigate whether two strategies commonly used to address limited training data and generalization (increasing the amount of training data and using LLM-based prompting) can mitigate the performance degradation observed under repository shift. We evaluate two prompting strategies with three representative LLMs. In the third phase, we develop a heterogeneous ensemble that combines statistical signals from the fine-tuned models with semantic predictions from an LLM. We evaluate both voting and meta-learning across the four study scenarios, and further analyze ensemble robustness through component ablation, error complementarity, SHAP-based importance, and alternative meta-learners.

We consider three issue categories, Bug, Feature, and Question, which are common issue types in prior issue-classification research~\cite{Novielli_ist,Novielli_jss,Gabriel}. We use RoBERTa and SetFit as the primary fine-tuned classifiers, motivated by their demonstrated effectiveness in prior issue-classification studies~\cite{Colavito,Izadi}. 

Our findings show that repository shift substantially reduces issue classification performance, with F1 decreasing by 11.8--15.6 points in average and by up tp 25.1 points for the more sensitive Question class. Neither increasing the training data nor applying LLM-based prompting consistently eliminates this degradation. In contrast, heterogeneous ensembles partially mitigate this effect: the meta-learning ensemble improves F1 by 1.5--5.9 points over the corresponding base-model configurations, with the largest gains observed under Cross-Repository conditions. The error analysis further shows that the meta-learner can exploit complementary predictions, including cases where only one or two base models correctly classify an issue, demonstrating that ensemble robustness arises from combining complementary signals rather than relying on a single model. Overall, our study addresses the following research questions:

\begin{itemize}
    \item \textbf{RQ1:} How does repository shift affect issue labeling performance?
    \item \textbf{RQ2:} To what extent can large-scale training data and LLMs mitigate repository shift?
    \item \textbf{RQ3:} Can ensemble learning improve robustness against repository shift?
    \item \textbf{RQ4:} How do heterogeneous models contribute to ensemble robustness?
\end{itemize}

The main contributions of this study are: 

\begin{itemize}
    \item We empirically evaluate fine-tuned issue classifiers across three repository scenarios and examine whether data scaling and LLM prompting can mitigate repository shift.
    \item We empirically evaluate an ensemble of fine-tuned models and LLMs across the same scenarios and analyzing component contributions. To the best of our knowledge, repository shift and heterogeneous ensembles have not been systematically studied in issue classification.
    \item We provide a replication package~\cite{replication_package} with source code, configurations, hyperparameters, and experimental results.
\end{itemize}

The remainder of this paper is organized as follows.~\secref{related-work} reviews related work on GitHub issue classification, repository shift, and ensemble learning.~\secref{methodology} describes the three-phase methodology of our study.~\secref{experimental_design} describes the datasets, models, and experimental design.~\secref{results} present the results of our research questions.~\secref{discussion} discusses the findings and future work, while~\secref{threats} discusses threats to validity. Finally,~\secref{conclusion} concludes the paper.

%% file: sections/related-work.tex
\section{Related Work}
\label{sec:related-work}

Early studies established that the textual content of issue reports provides useful signals for distinguishing issue types. Antoniol et al.~\cite{Antoniol2008} showed that textual features can distinguish corrective changes from enhancements, while Herzig et al.~\cite{Herzig2013} highlighted the consequences of inaccurate issue labeling for downstream software engineering tasks.
This line of work evolved toward automated issue classification on GitHub. Ticket Tagger~\cite{ticket_tagger} and its subsequent evaluation by Kallis et al.~\cite{ticket_tagger_scp} used a lightweight machine-learning approach based on fastText to classify issues into categories such as bug, enhancement, and question.
 
Transformer-based approaches, including CatIss~\cite{Izadi2022CatIss}, seBERT~\cite{Trautsch2022Predicting}, and other BERT-based classifiers~\cite{Bharadwaj2022GitHub,Siddiq2022BERT}, have demonstrated that pretrained encoders can capture contextual and distributional patterns in issue reports. More recent work has explored few-shot adaptation to reduce the amount of labeled data required for issue classification. Colavito et al.~\cite{Colavito} investigated SetFit-based few-shot classification using sentence-BERT representations, while Ebrahim and Joy~\cite{Ebrahim2024FewShot} proposed AdaptIRC, which uses parameter-efficient adapters on a RoBERTa model for few-shot issue classification. These studies show that pretrained encoders can learn task-specific textual patterns even when labeled data are limited. Therefore, we include RoBERTa and SetFit as baseline classifiers in our study. Their predictions provide learned statistical signals from the issue text.

LLMs have opened a new direction by enabling issue classification through Zero-Shot prompting, without task-specific fine-tuning. Colavito et al.~\cite{Colavito2024Leveraging} and Aracena et al.~\cite{Gabriel} investigated the use of generative LLMs for automated issue classification. They show that LLMs can infer issue types directly from issue descriptions using natural-language instructions. Subsequent benchmarking studies have compared multiple LLMs and prompting configurations across issue-classification datasets~\cite{Novielli_ist,Aracena2025Comparative}, revealing substantial variation in performance across models, prompts, and datasets. 
These findings suggest that LLMs provide a flexible source of semantic information for issue classification. Rather than treating LLMs as replacements for task-specific encoders, our study uses an LLM prediction as a complementary semantic signal alongside the statistical signals learned by fine-tuned encoders.

Ensemble learning offers a natural way to combine complementary predictive signals~\cite{Mienye,Zhou2025}. Recent work has also explored aggregating multiple LLM-based predictions for issue classification~\cite{DeVito2026TOSEM}. 
Such approaches primarily aggregate decisions from generative models, whereas our study investigates a heterogeneous ensemble that combines multiple forms of evidence: probability distributions from fine-tuned models (RoBERTa and SetFit) and semantic predictions from an LLM like Gemini.

On the other hand, Laiq et al.~\cite{Laiq2026Mapping} recently conducted a systematic mapping study and noted that examining generalizability (the repository shift problem) has received less attention in prior issue classification research, representing a gap that future research should address more directly. Thus, our work complements prior research on issue classification by focusing on the joint use of statistical, task-specific, and semantic signals for robust issue classification under the repository shift problem.

%% file: sections/methodology.tex
\section{Methodology}
\label{sec:methodology}
\begin{figure}[t]
\centering{\includegraphics[width=3.5in,height=2in]{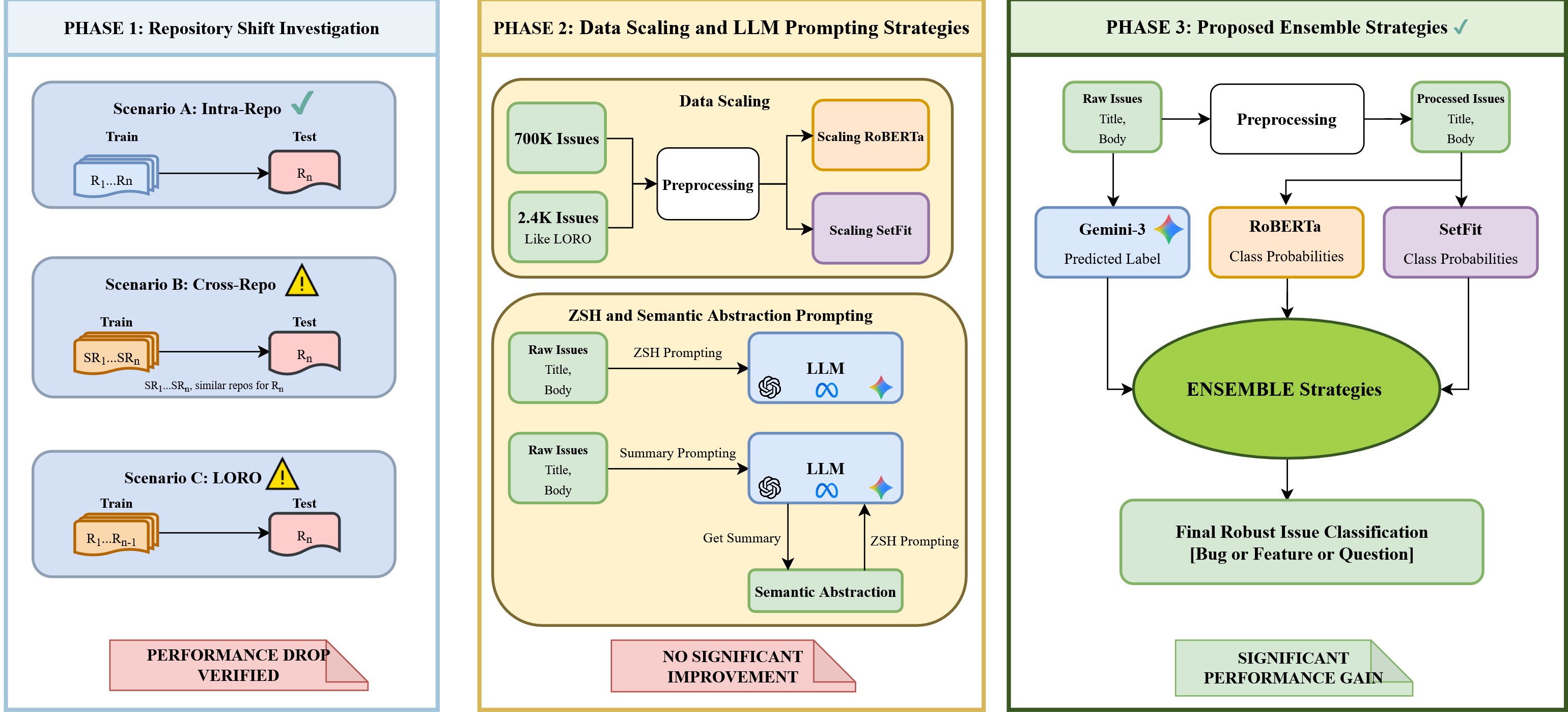}}
\caption{An overview of our study on the generalizability of issue classification approaches.}
\label{fig:study_overview}
\end{figure}

A major challenge in applying issue classification methods is the limited availability of repository-specific labeled data, as many GitHub issues remain unlabeled~\cite{Wang_2022}. Consequently, models may need to rely on labeled issues from other repositories~\cite{Izadi}. This introduces a repository shift and can reduce the generalizability of issue classifiers. To investigate this challenge and potential mitigation strategies, we design a set of experimental scenarios organized into three phases, as illustrated in~\figref{study_overview}.

In the first phase, we examine the impact of the repository shift on existing issue classifiers. In the second, we evaluate whether two commonly considered strategies, scaling the training data and applying LLM classification, can mitigate this challenge. In the third, we investigate two ensemble strategies, voting-based and meta-learning, that combine signals from fine-tuned models and LLMs, and we evaluate their effectiveness across different practical repository scenarios. Following prior studies~\cite{Novielli_ist,Novielli_jss,Gabriel}, we consider three issue categories: Bug, Feature, and Question. We use RoBERTa and SetFit as baseline fine-tuned models, as both have demonstrated strong performance in prior issue classification studies~\cite{Colavito,Izadi}.

\subsection{Phase 1: Repository Shift Investigation}

The main goal of this phase is to empirically examine and quantify how repository shift affects the generalizability of issue classification models. We define three evaluation scenarios: Intra-Repository, Cross-Repository, and Leave-One-Repository-Out (LORO). Each of these represents a different relationships between the training repositories and the target repository, and attempts to simulate conditions common in practical applications. All scenarios use the balanced 3K dataset ($R$) introduced in~\secref{experimental_design}. This dataset includes 600 issues from each of five repositories ($R_1$--$R_5$), with each $R_i$ denoting the set of issues from repository $i$. Based on this dataset, the three evaluation scenarios are defined according to their respective training and test configurations, as follows.

\subsubsection{Intra-Repository}
This scenario serves as the reference setting, modeling the minimum repository shift condition, which we then use to compare with the other scenarios. Since the two baseline models have different architectures and training requirements, we adopted a different training strategy for each.
For SetFit, given its few-shot learning capability, fine-tuning can be performed with a relatively small amount of data. For each repository $R_i$, a separate model is fine-tuned using a target-specific training set $T_i \subset R_i$ with $|T_i|=480$, corresponding to 80\% of $|R_i|$. The remaining 120 issues are reserved for evaluation.
For RoBERTa, given its larger parameter count, data from a single repository is insufficient for fine-tuning on its own. This scarcity can lead to overfitting.
To address this challenge, we fine-tune a single RoBERTa classifier on a pooled training set $T=\bigcup_{i=1}^{5}T_i, |T_i|=480, |T|=2{,}400,$ corresponding to 80\% of dataset $R$, using a balanced sample across repositories and classes. The remaining 600 issues are reserved for evaluation.
This design ensures that the RoBERTa classifier has access to issues from all target repositories during training, thereby providing the minimal repository shift condition for this model.

To reduce the sensitivity of the results to any particular train--test split, we use 5--fold cross-validation in this scenario. In each fold, the training and test sets are redefined, and the reported results are averaged across the five folds.

\subsubsection{Cross-Repository}
Prior studies have shown that using similar repositories as a source of training data can facilitate knowledge transfer across projects and improve the performance of software engineering tasks such as defect prediction~\cite{Bruno,Sun,Kamei}. For each target repository ($R_i$), we use a set of related external repositories selected based on functional similarity, as described in~\secref{datasets}.

To control for training-set size, the training data volume for each target repository was kept the same as in the Intra-Repository scenario. To this end, the number of issues selected for each target repository was set to 80\% of the samples within that repository in dataset $R$. Specifically, for each target repository $R_i$, we randomly selected 480 closed issues (80\% of $|R_i|$) from its selected similar repositories while maintaining class balance. Let $S_i$ denote this target-specific set of selected issues, such that $|S_i|=480$.

For SetFit, $S_i$ was used to train the model for the corresponding target repository. For RoBERTa, the five target-specific training sets were pooled into a single training set, $S=\bigcup_{i=1}^{5}S_i$, where $|S_i|=480$ and $|S|=2{,}400$. Thus, RoBERTa was trained on a pooled dataset with the same size as the 80\% training portion of dataset $R$ used in the Intra-Repository scenario. This scenario provides an intermediate setting between Intra-Repository and LORO.

\subsubsection{LORO}
In this scenario, the strongest repository shift condition is examined. The goal is to evaluate the generalizability of the classification models when no samples from the target repository are seen during training. 
For RoBERTa, for each target repository $R_i$, the training data consists of pooled issues from all other repositories ($R \setminus R_i$), and the model is then evaluated on the issues of the target repository ($R_i$). Thus, the target repository is completely unseen during training. To maintain a consistent training set size across scenarios, we use a balanced training set of 2,400 issues, equivalent to the training portion used in the other RoBERTa configurations.
For SetFit, a target-specific subset of 480 issues is randomly selected from the pooled issues of the four remaining repositories $(R \setminus R_i)$ to maintain class balance. The training set size is kept consistent with the corresponding SetFit configurations used in the previous scenarios. We use 5-fold cross-validation to reduce the sensitivity of the results to any particular train--test split. The final results are reported as the average performance across the five folds.

By comparing model performance across the three scenarios (Intra-Repository, Cross-Repository, and LORO), the effect of repository shift can be quantified. This comparison shows the extent to which changes in the relationship between the training repositories and the target repository affect the performance of issue classifiers. The corresponding results are reported and analyzed in~\secref{RQ1}.

\subsection{Phase 2: Data Scaling and LLM Prompting Strategies}

The goal of this phase is to empirically investigate whether increasing training data volume can reduce the performance degradation associated with repository shift. To isolate the effect of data volume, scaling is performed under an unseen-target setting, in which the target repository is completely excluded from training. This setting provides sufficient data from other repositories to increase training volume while preserving the repository shift condition. The evaluation is carried out in two complementary directions: \emph{Data Scaling} and \emph{Prompting Strategies}. 

\subsubsection{Data Scaling}
In this direction, we examine whether increasing the training data volume can improve the generalizability of the fine-tuned classifiers under the unseen-target setting. We adopt a model-specific scaling strategy based on the available training data.
For RoBERTa, we use a 700K-issue dataset introduced in NLBSE'2022~\cite{nlbse2022} to substantially increase the amount of training data. This large, general-domain dataset allows us to examine whether access to a substantially larger training corpus can improve generalization under repository shift~\cite{ticket_tagger,ticket_tagger_scp}.
For SetFit, we adopt the same train--test configuration as the RoBERTa-based LORO setting in Phase 1, while increasing the training set volume from 480 to 2,400 issues. We repeat this evaluation using 5-fold cross-validation to reduce sensitivity to any particular train--test split, and report the average performance across the five folds.

\subsubsection{Prompting Strategies}
In this direction, we evaluate whether LLMs can classify issues under two prompting strategies.

\emph{Zero-Shot Prompting}: We use a standard prompt structure adopted in prior work~\cite{Novielli_ist}. This prompt consists of five main components: input format, task description, label descriptions, the issue text, and output instructions. 
We focus on zero-shot prompting rather than few-shot prompting, as prior evidence on issue report classification has not shown consistently improved performance for few-shot prompting over the zero-shot setting~\cite{Novielli_ist}.
Due to space constraints, the complete prompt is provided in our replication package.

\emph{Semantic Abstraction Prompting}:
Prior studies have shown that using intermediate representations can improve a model's reasoning and decision-making process~\cite{Wang,Fei,Wei}. Motivated by this finding, we introduce a two-step prompting strategy to reduce the potential impact of extraneous technical details in issue bodies, such as reproduction steps, logs, and implementation details. First, the LLM converts the issue text into a compact semantic abstraction. Second, this intermediate representation is provided to the model together with the same zero-shot prompt, which is then used to predict the final label.
The corresponding results are reported and analyzed in~\secref{RQ2}.

\subsection{Phase 3: Proposed Ensemble Strategies}

In this phase, we investigate whether combining fine-tuned models with LLM-based predictions improves issue classification under repository shift. Our ensemble strategies combine complementary signals from RoBERTa, SetFit, and LLMs. The fine-tuned models provide prediction signals learned from labeled issue data, while LLMs provide an additional semantic signal derived directly from the issue text. We consider two ensemble strategies, described below.

\subsubsection{Voting-based Ensemble}
This strategy uses hard majority voting~\cite{zhou_ensemble,Kuncheva,Mienye,Matloob}. The fine-tuned models and one LLM independently predict an issue label. The final prediction is the class that receives the most votes among \emph{Bug}, \emph{Feature}, and \emph{Question}. This approach provides a simple rule-based mechanism for combining predictions from heterogeneous models.

\subsubsection{Meta-learning Ensemble}
This strategy combines outputs from heterogeneous models using a learned meta-learner~\cite{zhou_ensemble,Mienye,Matloob}. Specifically, the probability vectors from RoBERTa and SetFit provide statistical signals, while the label predicted by Gemini provides a semantic signal. The meta-learner learns to combine these complementary inputs rather than relying on a fixed decision rule.
To evaluate the effectiveness of the proposed ensemble strategies, we apply them across four study scenarios: Intra-Repository, Cross-Repository, LORO, and Scaling. The 3K benchmark dataset is split into training and test sets following the experimental settings from the previous phases. We use 5-fold cross-validation to reduce sensitivity to any particular train--test split and report the average performance across the five folds. The corresponding results are presented and analyzed in~\secsref{RQ3}{RQ4}.

%% file: sections/experimental-setting.tex
\section{Experimental Design}
\label{sec:experimental_design}

\subsection{Datasets}
\label{sec:datasets}
\subsubsection{Benchmark Dataset}
The benchmark dataset, introduced in the NLBSE'24 challenge~\cite{nlbse24}, consists of 3,000 closed issues from five open-source GitHub repositories: React, TensorFlow, Visual Studio Code, Bitcoin, and OpenCV, with 600 issues from each repository. 
This dataset was chosen as the main benchmark for the study because it provides an established, multi-repository benchmark for issue report classification and has been used in recent empirical studies to evaluate fine-tuned and language models~\cite{nlbse24,Colavito}. Its multi-repository structure also enables systematic examination of model performance across scenarios that vary between the training repositories and the target repository.
The LLMs are evaluated once on the complete 3K set, and their predictions are then reused as fixed semantic signals across the different scenarios and ensemble evaluations.

\subsubsection{Large-scale Dataset}
The large-scale dataset, introduced in the NLBSE'22 challenge~\cite{nlbse22}, contains more than 800K closed issues from a wide range of GitHub projects. In this study, its 700K issue training portion is used to fine-tune the scaled RoBERTa model, enabling us to examine whether substantially increasing the training data can improve generalization under repository shift.

\subsubsection{Similar-Repositories Dataset} 
For the Cross-Repository scenario, we constructed a dataset of functionally similar repositories for each of the five target repositories. Repositories were selected through a manual process involving two software experts. The experts independently used GitHub's search feature to identify candidate repositories, using the target repository's issue labels as search keywords, and reviewed repository descriptions and README files to assess functional similarity. Repositories were considered suitable if they contained closed issues labeled Bug, Feature, or Question, or their equivalents. The experts then discussed the candidates they identified in common and agreed on the most suitable repositories, using GitHub stars as a secondary selection criterion. To increase training-data diversity and reduce dependence on the labeling practices of any single repository, three or four similar repositories were selected for each target repository. The selected repositories are presented in~\tabref{similar_repos}.

Original repository labels were mapped to the three-class structure of Bug, Feature, and Question, and the resulting issues were pooled across the selected repositories. Details of the label mapping are provided in the replication package. To maintain the same training-set size as the Intra-Repository and LORO scenarios, we sampled 2,400 class-balanced issues in total from the selected similar repositories, yielding 480 issues per target repository. The resulting issues were used to construct the Cross-Repository training sets described in~\secref{methodology}.


\begin{table}
    \caption{Target repositories and their selected similar repositories.}
    \centering
    \begin{tabular}{lp{.6\linewidth}}
    \hline
        \textbf{Target Repository} &
        \textbf{Similar Repositories} \\
    \hline
        facebook/react &
        angular/angular, solidjs/solid, sveltejs/svelte, vuejs/core \\
    \hline
        tensorflow/tensorflow &
        alibaba/MNN, keras-team/keras, tracel-ai/burn \\
    \hline
        microsoft/vscode &
        CodeEditApp/CodeEdit, eclipse-theia/theia, lapce/lapce, microsoft/monaco-editor \\
    \hline
        bitcoin/bitcoin &
        dogecoin/dogecoin, ethereum/go-ethereum, monero-project/monero \\
    \hline
        opencv/opencv &
        CVCUDA/CV-CUDA, kornia/kornia, roboflow/supervision, scikit-image/scikit-image \\
    \hline
    \end{tabular}
    \label{tab:similar_repos}
\end{table}

\subsection{Models} 
Our study considers three groups of models. First, we use RoBERTa and SetFit as the primary fine-tuned classifiers and baselines. Their training configurations are tailored to each model and experimental scenario, as described in~\secref{methodology}. Second, we evaluate both prompting strategies with three representative LLMs from proprietary and open-source families: GPT-4o-mini, Gemini-2.5-Flash, and Llama-3-8B-Instruct\footnote{Hereafter, these models are referred to as GPT-4o, Gemini, and Llama, respectively, throughout the paper.}.
These models were selected for their strong classification performance in a recent comprehensive study of LLMs for issue report classification~\cite{Novielli_ist}.
Based on Phase 2 results (\secref{RQ2}), Gemini serves as the LLM component of the ensemble in Phase 3 (\secsref{RQ3}{RQ4}). 
Finally, for the meta-learning ensemble, we use a multilayer perceptron (MLP) as the primary meta-learner. The MLP combines the probability vectors from RoBERTa and SetFit with Gemini's predicted label to produce the final class prediction. Alternative meta-learners, including Random Forest, XGBoost, and Logistic Regression, are evaluated in~\secref{RQ4}. 

\subsection{Dataset Preparation} 
In our experiments, each sample consists of the issue title and body. For FLMs, following prior studies~\cite{Novielli_jss,Gabriel}, we apply preprocessing to remove links, mentions, emojis, HTML tags, and common textual noise. Code snippets and images are replaced with \texttt{<code>} and \texttt{<img>} tokens, respectively, preserving their presence in the input while avoiding unnecessary content. For LLMs, we use the original issue text without preprocessing to preserve its linguistic context and structure. 


%% file: sections/results.tex
\section{Results}
\label{sec:results}
In this section, we present and analyze the empirical findings obtained from the experiments, and use the results to answer the research questions.

\begin{table}
    \caption{Baseline results of model evaluation across different repository shift scenarios for RQ1.}
    \centering
    \makebox[\linewidth][c]{
    \begin{tabular}{llccc}
        \hline       
        \textbf{Setting} & 
        \textbf{Model} &  
        \textbf{Precision} & 
        \textbf{Recall} & 
        \textbf{F1-score} \\
        \hline
        
        \multirow{2}{*}{Intra-Repository} 
        & RoBERTa       & 81.1 & 80.9 & 80.8 \\
        & SetFit        & 76.0 & 76.0 & 75.9 \\
        \hline
        
        \multirow{2}{*}{Cross-Repository} 
        & RoBERTa & 70.4 & 68.1 & 67.4 \\
        & SetFit  & 64.9 & 62.4 & 60.3 \\
        \hline
        
        \multirow{2}{*}{LORO} 
        & RoBERTa   & 71.0 & 70.1 & 69.0 \\
        & SetFit    & 62.0 & 62.1 & 60.8 \\
        \hline
        
    \end{tabular}
    }
\label{tab:rq1_results}
\end{table}

\subsection{RQ1: Impact of Repository Shift on Issue Labeling Performance}
\label{sec:RQ1}
To answer this research question, we evaluated two base models, RoBERTa and SetFit, across three scenarios: Intra-Repository, Cross-Repository, and LORO.~\tabref{rq1_results} reports the performance achieved. The results clearly show that repository shift has a substantial impact on the performance of both models.
RoBERTa achieves an F1 of 80.8\% in the Intra-Repository scenario, but this drops to 67.4\% in the Cross-Repository scenario and 69.0\% in LORO, representing losses of 13.4 and 11.8 points, respectively, compared with the Intra-Repository setting. SetFit shows a similar pattern. In this model, F1 drops from 75.9\% in the Intra-Repository scenario to 60.3\% and 60.8\% in the Cross-Repository and LORO scenarios, a decrease of 15.6 and 15.1 points, respectively.
Our stratified bootstrap analysis confirms this decrease in performance. For RoBERTa, the 95\% confidence intervals achieved for comparing Intra-Repository with Cross-Repository and LORO are [11.46, 14.83] and [9.43, 12.53], respectively. For SetFit, the corresponding intervals are [12.38, 16.05] and [12.57, 16.20]. Because none of these intervals include zero, the observed drop in F1 is statistically significant for both models across both repository-shift scenarios. These results suggest that even state-of-the-art fine-tuned classifiers depend heavily on the data distribution of their training repositories, and their performance decreases considerably when evaluated on unseen repositories.

On the other hand, Recall decreases more than Precision. For RoBERTa, moving from the Intra-Repository to the Cross-Repository scenario results in decreases of 12.8 in Recall and 10.7 in Precision. SetFit shows similar results. This pattern suggests that repository shift affects the model's ability to correctly identify instances of the target classes more than it affects the correctness of its predictions. 

\begin{figure}[t]
    \centerline{\includegraphics[width=2.5in,height=1.1in]{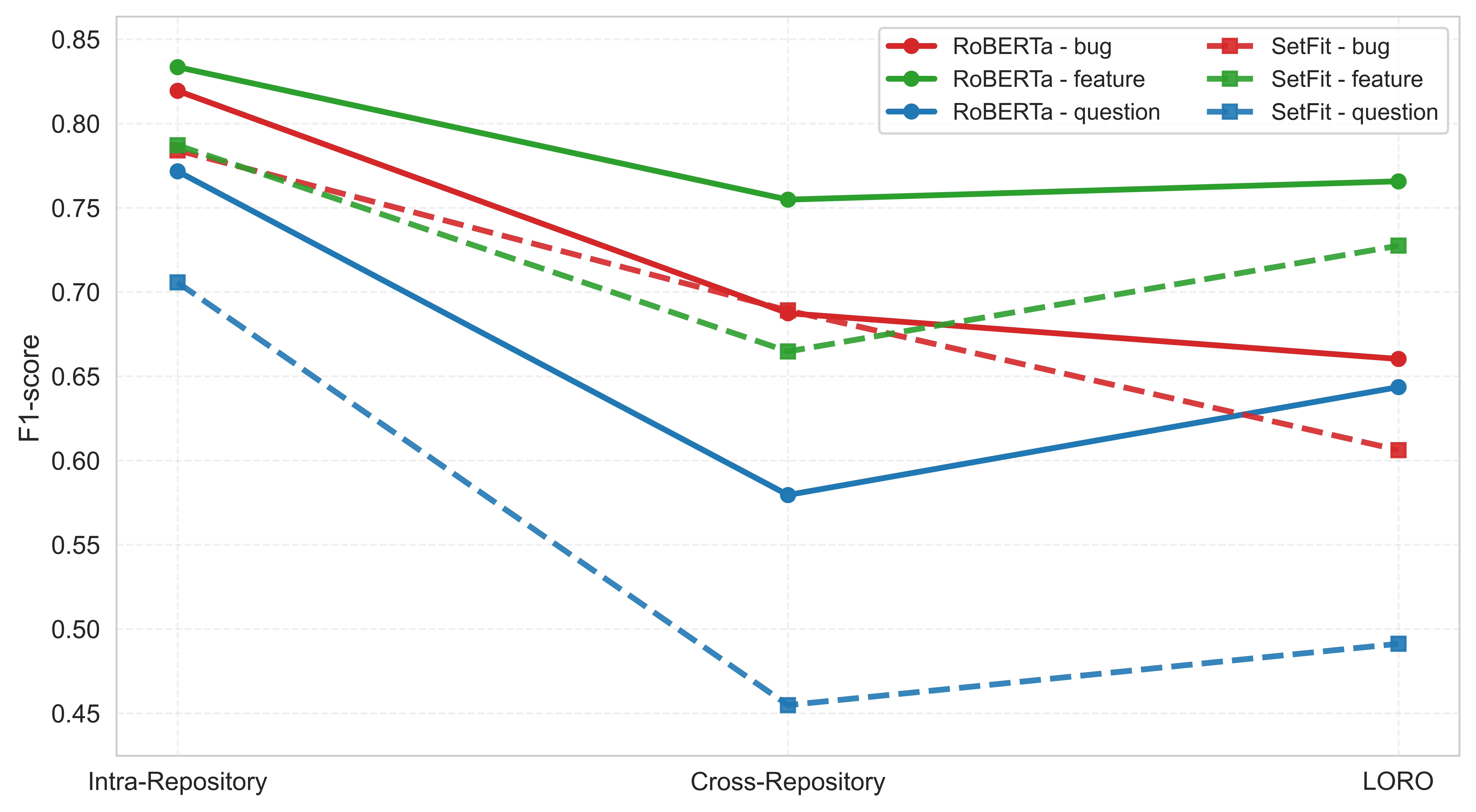}}
    \caption{Macro F1 trends broken down by category across different scenarios for RQ1.}
    \label{fig:rq1_line_chart}
\end{figure}




\begin{figure*}[t]
    \centering

    \begin{subfigure}{0.49\textwidth}
        \centering
        \includegraphics[width=0.8\linewidth,height=1.1in]{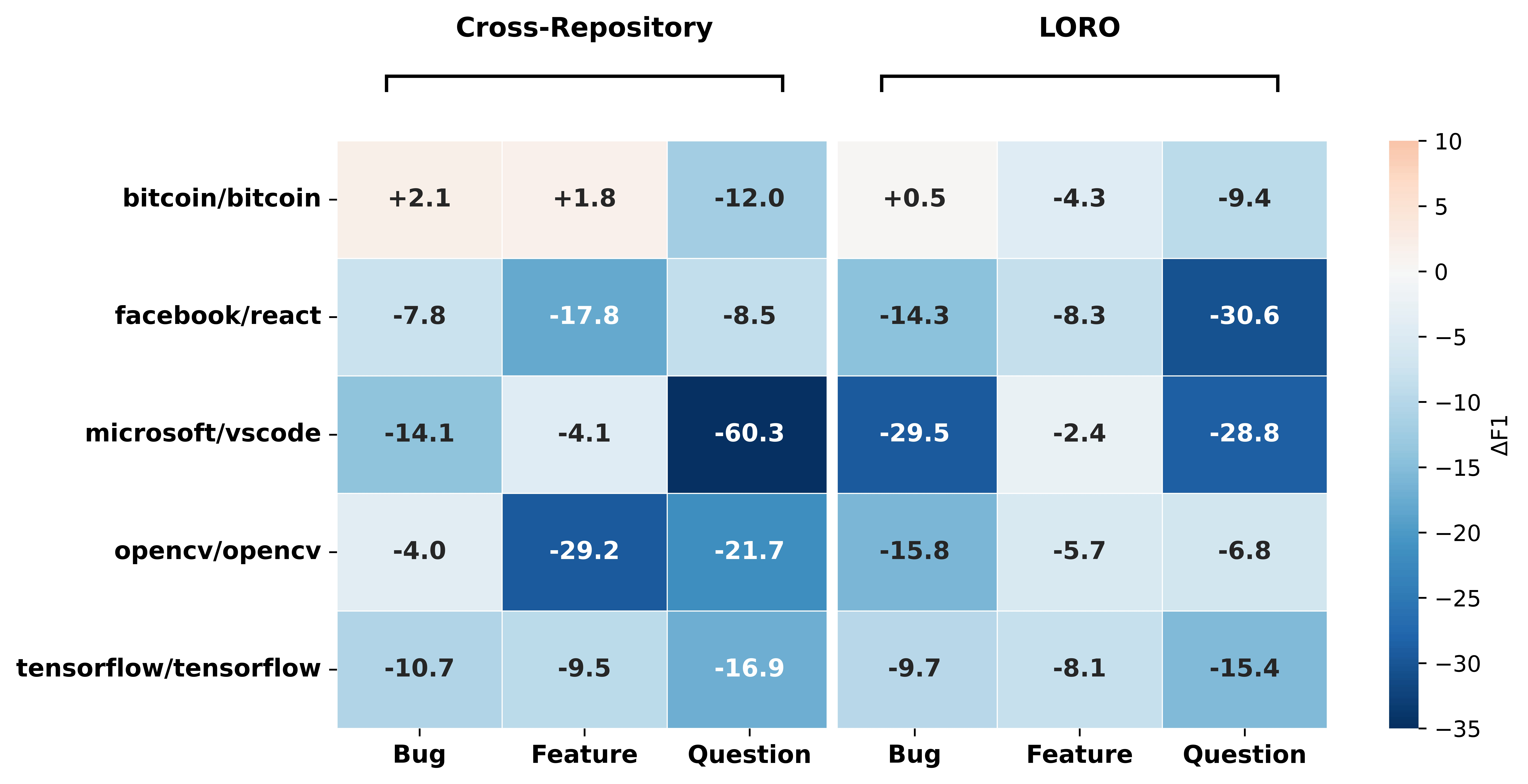}
        \caption{SetFit Model}
        \label{fig:rq1_heatmap_setfit}
    \end{subfigure}
    \hfill
    \begin{subfigure}{0.49\textwidth}
        \centering
        \includegraphics[width=0.8\linewidth,height=1.1in]{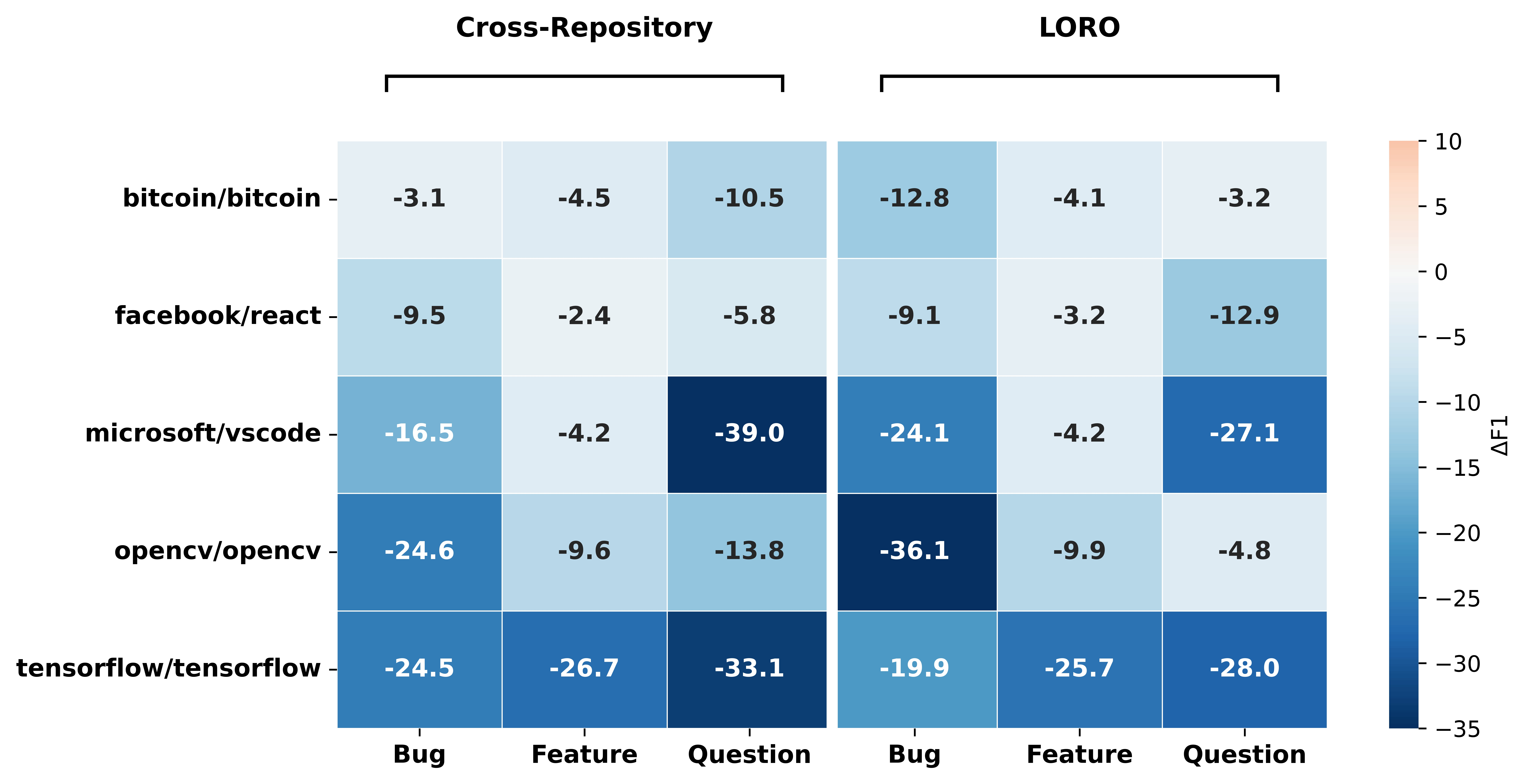}
        \caption{RoBERTa Model}
        \label{fig:rq1_heatmap_roberta}
    \end{subfigure}

    \caption{Repository shift ratio across Cross-Repository and LORO scenarios relative to Intra-Repository performance.}
    \label{fig:rq1_heatmaps}
\end{figure*}

\figref{rq1_line_chart} shows the results broken down by the Bug, Feature, and Question classes. As shown, repository shift does not affect all classes equally. Across both models, the Feature class remains relatively stable across the three scenarios. For RoBERTa, F1 decreases from about 83.3\% in the Intra-Repository scenario to 75.4\% and 76.5\% in Cross-Repository and LORO, respectively. For SetFit, the values decrease from 79.0\% to 66.3\% and 72.8\%, respectively. By contrast, the Question class is more sensitive to repository shift. For RoBERTa, the Question F1 decreases from about 77.2\% in the Intra-Repository scenario to 58.0\% in Cross-Repository and 64.4\% in LORO. SetFit follows a similar pattern, with the Question F1 decreasing from about 70.6\% in Intra-Repository to 45.5\% in Cross-Repository and 49.1\% in LORO. 
One possible reason the models handle unseen data so differently across classes is the language patterns each class tends to use. Question issues usually rely more on repository-specific terms (such as component and function names) and the local development context, so their language patterns carry over less well to other repositories. On the other hand, the relative stability of the Feature class may stem from more general language patterns shared across software projects. To test this hypothesis quantitatively, we follow prior work~\cite{Alkhalifa} and use the Jaccard index to measure vocabulary overlap between the training data and the target repository across different scenarios and classes. A higher Jaccard value indicates a smaller vocabulary gap between the two.

Next, to examine the correlation between vocabulary differences and performance decrease, we computed Spearman's rank correlation between Jaccard and the F1 drop relative to the Intra-Repository scenario. In both the Cross-Repository and LORO scenarios, Jaccard shows a fairly strong negative correlation with the F1 decrease ($\rho=-0.661$, $
p=0.038$ and $\rho=-0.648$, $p=0.043$, respectively). Since the F1 drop is defined as the F1 in the Intra-Repository scenario minus the F1 in the repository-shift scenario, these negative correlations indicate that cases with less vocabulary overlap between the training data and the target repository tend to lose more performance. Therefore, the vocabulary patterns related to a class’s issues may vary between repositories, which could explain the reduced predictability of the fine-tuned models.

However, the overall class-level trends do not fully reveal the considerable heterogeneity at the repository level.~\figref{rq1_heatmaps} shows the change in F1 relative to the Intra-Repository scenario for each repository and each class. The results show that the effect of repository shift varies across repository-class combinations. For example, in the VSCode repository, the Question class suffers a sharp drop. For SetFit, its F1 falls by 62.0\% and 35.4\% points in the Cross-Repository and LORO scenarios, respectively. For RoBERTa, the corresponding drops are 38.0\% and 24.0\% points. By contrast, the Feature class in the same repository remains relatively stable, with drops of only 4.0\% and 1.6\% points for SetFit and 4.9\% and 2.6\% for RoBERTa. This difference within a single repository suggests that the impact of repository shift cannot be explained by a repository's overall difficulty alone, and that the nature of the issue class also plays an important role in how well a model generalizes.

The TensorFlow repository shows a different pattern. With SetFit, all three classes show a notable drop in performance: the F1 decrease ranges from 15.9\% to 31.0\% points in Cross-Repository and from 17.9\% to 25.6\% in LORO. On the other hand, Bitcoin shows relatively small changes in most repository-class combinations, and with RoBERTa the F1 of the Feature class even rises by 0.8\% points in Cross-Repository. These differences show that repository shift is not a uniform phenomenon, and that its severity depends on the specific combination of repository and class. Another notable point is that the overall performance of Cross-Repository and LORO is similar, even though their patterns of performance loss at the repository-class level differ. RoBERTa achieves F1 scores of 67.4\% and 69.0\% in these two scenarios, respectively, while SetFit achieves 60.3\% and 60.8\%. Therefore, training on manually selected, similar repositories does not close the generalization gap on unseen repositories. Moreover, the different patterns in~\figref{rq1_heatmaps} suggest that repository similarity alone is not sufficient to explain how difficult Cross-Repository classification is.

\begin{answerbox}
\textbf{Answer to RQ1}: Repository shift causes a substantial, statistically significant decrease in issue classification performance. 
The severity of this effect varies considerably across repositories and classes.
The Question class is more sensitive to repository shift, whereas the Feature class is generally more stable. Moreover, building the training data from similar repositories does not provide a proper solution to the repository shift problem.
\end{answerbox}

\subsection{RQ2: Generalization of Large-Scale Models and LLMs}
\label{sec:RQ2}
~\tabref{rq2_results} shows the overall performance of existing approaches to improving the generalization of issue classifiers. These approaches include increasing the amount of training data (data scaling) and using LLMs in Zero-Shot and Semantic Abstraction (SA) settings.
The results show that simply increasing the amount of training data does not resolve repository shift. Scaling RoBERTa, despite being trained on a very large corpus, achieves an F1 of 67.5\%. This is nearly the same as the issue classifier's performance in the Cross-Repository scenario (in RQ1) and remains far from the Intra-Repository performance. Similarly, Scaling SetFit, which uses 2.4K balanced samples from the original benchmark dataset under the LORO setting, achieves an F1 of 61.9\%. Comparing these results with those from the first phase shows that more data alone cannot overcome the generalization limit under repository shift. Therefore, fine-tuned classifiers still cannot properly distinguish noise in unseen domains from the underlying conceptual patterns.

Likewise, the zero-shot evaluation shows that applying LLMs with the existing proposed methods is not effective at solving the problem. Gemini-2.5-Flash delivers the best performance among all the evaluated models, with an F1 of 67.0\% in the zero-shot setting, and comes close to Scaling RoBERTa. GPT-4o-mini and Llama-3-8B follow, with 62.2\% and 60.5\%, respectively.
Moreover, comparing Zero-Shot and Semantic Abstraction results shows that applying semantic summarization not only fails to improve performance but, in some cases, actually harms it. Specifically, the F1 score decreases to 64.3\% for Gemini and to 57.4\% for Llama. A closer look at the class level shows that this drop comes mainly from weaker performance on the Question class. For example, with Gemini, the F1 of the Question class falls by 5.6 points, while the Feature and Bug classes drop by only 0.8 and 0.9 points, respectively. This could be because the summarization process strips out some of the subtle, repository-specific cues that are essential for correctly recognizing user questions. Overall, the results suggest that although LLMs have stronger reasoning and semantic understanding when facing data outside their training domain, applying them in the usual way does not help solve the repository shift problem.

Examining the classes individually reveals that LLMs perform differently across each category. For the Bug class, LLMs in the Zero-Shot setting achieve very high Recall (92.5\% to 95.7\%) but exhibit low Precision (49.6\% to 57.6\%). This reflects a strongly conservative tendency to avoid missing real bugs, though it results in more False Positives. The Question class, by contrast, remains the most challenging. Its Recall ranges from 25.2\% to 37.6\%, while its Precision is comparatively higher, ranging from 66.8\% to 76.8\%. This suggests the models can identify a question only when the cues are very clear. Among them, Gemini strikes a better balance between Precision and Recall, achieving an F1 of 48.9\%. Finally, the Feature class shows the most stable behavior. For Gemini, Precision reaches 88.0\%, Recall 75.4\%, and F1 80.9\%. This indicates that the patterns of new feature requests in software repositories can be predicted by Zero-Shot LLMs without any information about the same repository.

\begin{answerbox}
\textbf{Answer to RQ2}: Data scaling and the use of LLMs in Zero-Shot and Semantic Abstraction settings do not effectively address the repository shift issue. However, LLMs in the Zero-Shot setting perform impressively on the Feature class, approaching the performance of Intra-Repository models.
\end{answerbox}

\begin{table}
    \caption{Baseline results for the existing repository-shift solution in RQ2.}
    \centering
    \makebox[\linewidth][c]{
    \begin{tabular}{llccc}
        \hline       
        \textbf{Setting} & 
        \textbf{Model} &  
        \textbf{Precision} & 
        \textbf{Recall} & 
        \textbf{F1-score} \\
        \hline
        
        \multirow{2}{*}{FLM-Scaling} 
        & RoBERTa-700K & 73.3 & 68.4 & 67.5 \\
        & SetFit-2.4K  & 64.3 & 63.3 & 61.9 \\
        \hline
        
        \multirow{3}{*}{LLM-ZSH} 
        & GPT-4o  & 72.5 & 65.6 & 62.2 \\
        & Gemini  & 74.0 & 69.0 & 67.0 \\
        & Llama   & 68.5 & 64.1 & 60.5 \\
        \hline
        
        \multirow{3}{*}{LLM-SA} 
        & GPT-4o  & 72.1 & 65.6 & 62.6 \\
        & Gemini  & 73.5 & 66.7 & 64.3 \\
        & Llama   & 67.2 & 61.1 & 57.4 \\
        \hline
        
    \end{tabular}
    }
\label{tab:rq2_results}
\end{table}

\subsection{RQ3: Ensemble Learning for Robust Issue Classification}
\label{sec:RQ3}
This research question aims to evaluate whether combining predictions from fine-tuned models and LLMs in a proposed ensemble method can mitigate the limitations of each model when used alone. We also examine whether an ensemble-based model can improve classification performance across different repository shift scenarios. To this end, we propose two ensemble strategies, Voting-Based and Meta-Learning, across the four settings studied in this paper: FLM-Scaling, Intra-Repository, Cross-Repository, and LORO. The results are presented in~\tabref{rq3_results}.

To compare the two ensemble strategies, we use model outputs matched to each scenario across all four settings. This experiment also relies on the labels predicted by Gemini, which achieved the highest F1 among the LLMs in the Zero-Shot setting in RQ2. In the Voting-Based ensemble, we take a vote among the labels predicted by Gemini, RoBERTa, and SetFit. The RoBERTa and SetFit models used in each row are selected to match the setting; for example, in the FLM-Scaling setting, we use the models trained on the scaled data. In the Meta-Learning ensemble, Gemini's predicted label serves as a semantic signal, while the output probability vectors from RoBERTa and SetFit serve as statistical signals. Both are fed into the meta-learner. As with the Voting-Based ensemble, the RoBERTa and SetFit models are matched to each setting. The main difference between the two strategies lies in how the outputs are combined: the Voting-Based ensemble applies a fixed majority-voting rule, whereas the Meta-Learning ensemble leaves it to the meta-learner to determine how to combine these heterogeneous signals.

Overall, the results show that ensemble models improve classification performance compared to individual models. Across the four scenarios, the Meta-Learning ensemble improves F1 by 3.4, 1.9, 5.9, and 1.5 points, respectively\footnote{Unless otherwise stated, results for the four scenarios are reported in the following order: FLM-Scaling, Intra-Repository, Cross-Repository, and LORO.}, over RoBERTa, the strongest baseline in RQ1. The Voting-Based ensemble also raises F1 under repository-shift conditions, by 2.2, 0.6, and 0.4 points for FLM-Scaling, Cross-Repository, and LORO, respectively. In every case, ensemble models outperform individual models, with one exception: the voting-Based model in the Intra-Repository setting, which falls 1.1 points below RoBERTa. These gains are especially notable for the Meta-Learning model under repository-shift conditions, in Cross-Repository and FLM-Scaling. To confirm that these gains are not due to sampling noise, we used a paired stratified bootstrap with 5,000 iterations and a 95\% confidence interval for the F1 difference. Compared to RoBERTa, the confidence intervals for the four scenarios are [1.99, 4.32], [1.06, 2.76], [4.77, 7.31], and [0.31, 2.53], respectively. The F1 score difference remains positive in all cases, but the gap is narrower for Intra-Repository and LORO than for Cross-Repository.

\begin{figure}[t]
    \centerline{\includegraphics[width=3in,height=1.2in]{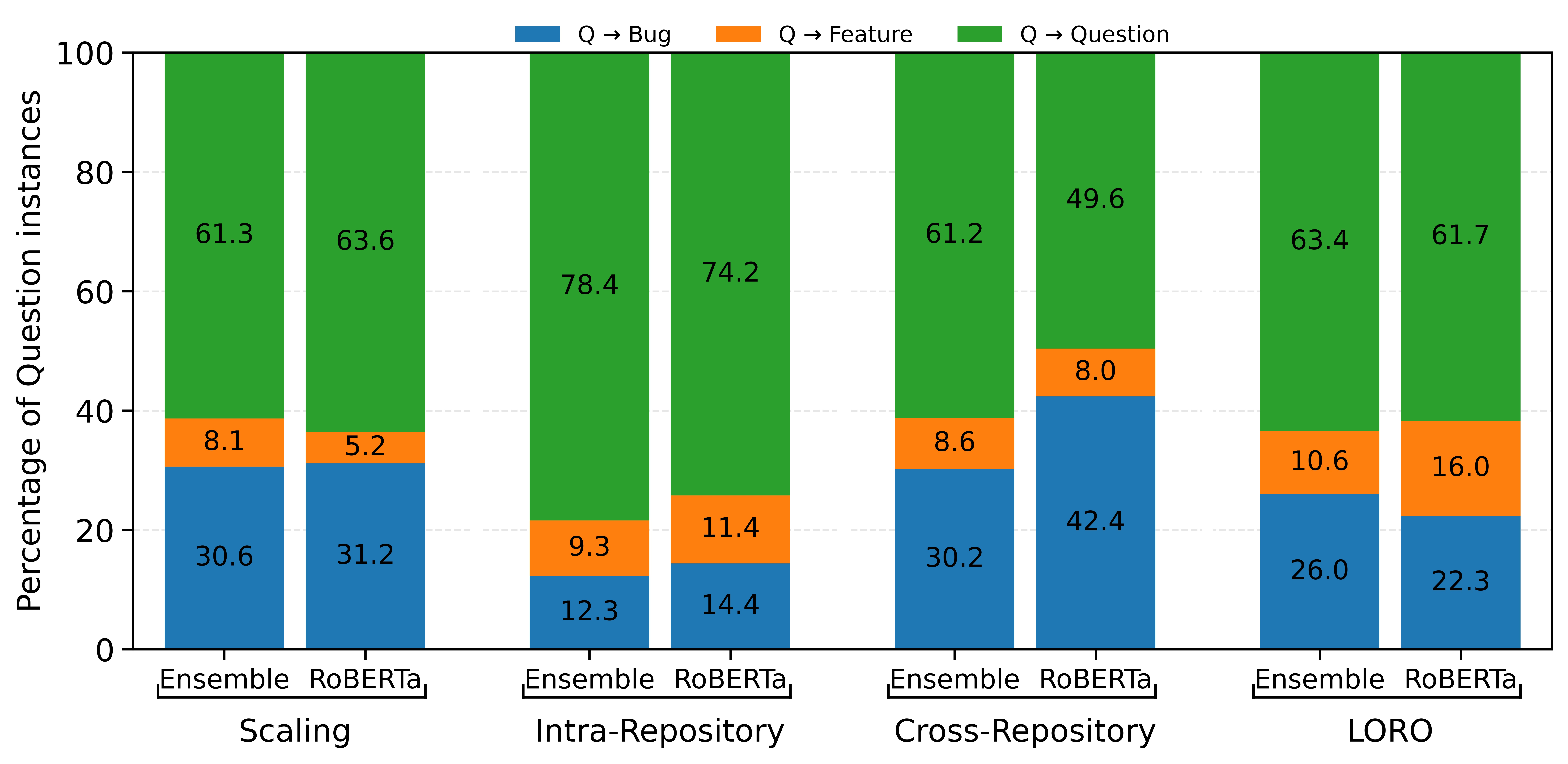}}
    \caption{Distribution of predicted classes for real Question-class samples by RoBERTa and the Meta-Learning ensemble across the four experimental scenarios.}
    \label{fig:rq3_stacked_bar}
\end{figure}

Furthermore, comparing the two ensemble strategies reveals that Meta-Learning surpasses Voting-Based, particularly in Intra-Repository and Cross-Repository scenarios, where it exceeds Voting-Based by 3.0 and 5.3 F1 points, respectively. The confidence intervals for the F1 difference are [0.37, 2.65], [2.07, 4.00], [3.86, 6.45], and [0.41, 2.81]. These intervals also show that Meta-Learning delivers a meaningful improvement in every scenario. The largest gap is in Cross-Repository, where Meta-Learning improves F1 by roughly 5.2 points compared with Voting-Based. This finding suggests that giving equal weight to each model's predictions via majority voting may not fully capture the complementary information in the models' outputs. Meta-Learning, by contrast, can combine the probabilities produced by the fine-tuned models with the LLM's predictions and, using the training data, learn how to make use of these different signals.
To examine how the ensemble affects classification errors,~\figref{rq3_stacked_bar} shows the distribution of predictions for real Question-class samples made by RoBERTa, the strongest baseline model, and by the Meta-Learning model, the strongest ensemble model, across the four scenarios. We focus on this class because, as shown in RQ1, Question is the most sensitive of the three classes in many conditions, especially under repository shift.

\begin{table}
    \caption{Performance of voting-based and meta-learning ensembles across different repository shift scenarios for RQ3.}
    \centering
    \makebox[\linewidth][c]{
    \begin{tabular}{llccc}
        \hline
        \textbf{Ensemble} &
        \textbf{Base Models} &
        \textbf{Precision} &
        \textbf{Recall} &
        \textbf{F1-score} \\
        \hline

        \multirow{4}{*}{Voting-Based}
        & Gemini + Scaling           & 74.8 & 70.8 & 69.7 \\
        & Gemini + Intra-Repo & 81.1 & 79.9 & 79.7 \\
        & Gemini + Cross-Repo & 74.1 & 69.6 & 68.0 \\
        & Gemini + LORO             & 72.2 & 70.3 & 69.4 \\
        \hline

        \multirow{4}{*}{Meta-Learning}
        & Gemini + Scaling           & 74.8 & 71.7 & 70.9 \\
        & Gemini + Intra-Repo & 83.0 & 82.8 & 82.7 \\
        & Gemini + Cross-Repo & 74.7 & 73.8 & 73.3 \\
        & Gemini + LORO             & 72.6 & 71.3 & 70.5 \\
        \hline

    \end{tabular}
    }
\label{tab:rq3_results}
\end{table}

The largest improvement appears in the Cross-Repository scenario. Recall for the Question class rises from 49.6\% with RoBERTa to 61.2\% with the ensemble. This gain stems mainly from fewer samples being misclassified as Bug: the Question → Bug error falls from 42.4\% to 30.2\%. By contrast, the Question → Feature error changes little (from 8.0\% to 8.6\%). This pattern suggests that the ensemble corrects part of RoBERTa's systematic errors in recognizing Question. A similar trend appears in Intra-Repository, though less strongly. Question Recall rises from 74.2\% to 78.4\%, while the Question → Bug and Question → Feature errors drop from 14.4\% and 11.4\% to 12.3\% and 9.3\%, respectively. This shows that the ensemble can fix some Question-class errors even when the base model is trained on data from the same repository. That said, the effect isn't consistent across all scenarios. In LORO, Question Recall rises only from 61.7\% to 63.4\%, while the Question → Bug error actually increases, from 22.3\% to 26.0\%. In Scaling, Question Recall even dips slightly, from 63.6\% to 61.3\%. So the ensemble's improvement can't be attributed to a uniform reduction in all Question-class errors. Overall, this analysis shows that the ensemble's benefit isn't just a numerical bump in F1; under repository shift, it can also fix certain systematic class errors, particularly Question → Bug, though this effect is not consistent across every scenario.

\begin{answerbox}
\textbf{Answer to RQ3}: Ensemble learning can improve the robustness of issue classification models under repository shift. The Meta-Learning ensemble outperforms both the individual models and the Voting-Based ensemble across all four scenarios, with the largest gain under Cross-Repository conditions. However, the magnitude of this improvement depends on the shift repository scenario and the types of errors in the base models.
\end{answerbox}

\subsection{RQ4: Understanding Ensemble Robustness through Heterogeneous Models}
\label{sec:RQ4}
To examine the role of heterogeneous models in the ensemble's robustness, we carried out the analysis from four angles: (1) an ablation study to quantify each model's contribution, (2) an analysis of error complementarity to assess how the models' error patterns differ, (3) a SHAP analysis to assess how the meta-learner uses the different signals, and (4) a comparison of several meta-learners to assess how much the results depend on the choice of ensemble model.

\subsubsection{Ablation analysis}
\tabref{rq4_ablation} shows the results of the ablation study. First, using this component-removal analysis, we compared the full ensemble's performance against four scenarios, each with one of the models (Gemini, RoBERTa, or SetFit) removed. Removing any of the three models reduces F1 across all scenarios, but the magnitude of the drop varies by scenario. RoBERTa's removal causes the largest average drop (2.46\% points), with the biggest effect seen in Intra-Repository (3.7\% points). Gemini's contribution, by contrast, stands out more under repository shift: removing it costs 5.2\% and 2.6\% points of F1 in Cross-Repository and LORO, respectively, while in Intra-Repository the drop is only 0.1\% points. SetFit's contribution is smaller, but removing it still leads to an F1 drop across all scenarios. So the models' contributions are not uniform; they shift depending on the repository conditions.

\subsubsection{Error complementarity}
\begin{figure}[t]
    \centerline{\includegraphics[width=3in,height=1.2in]{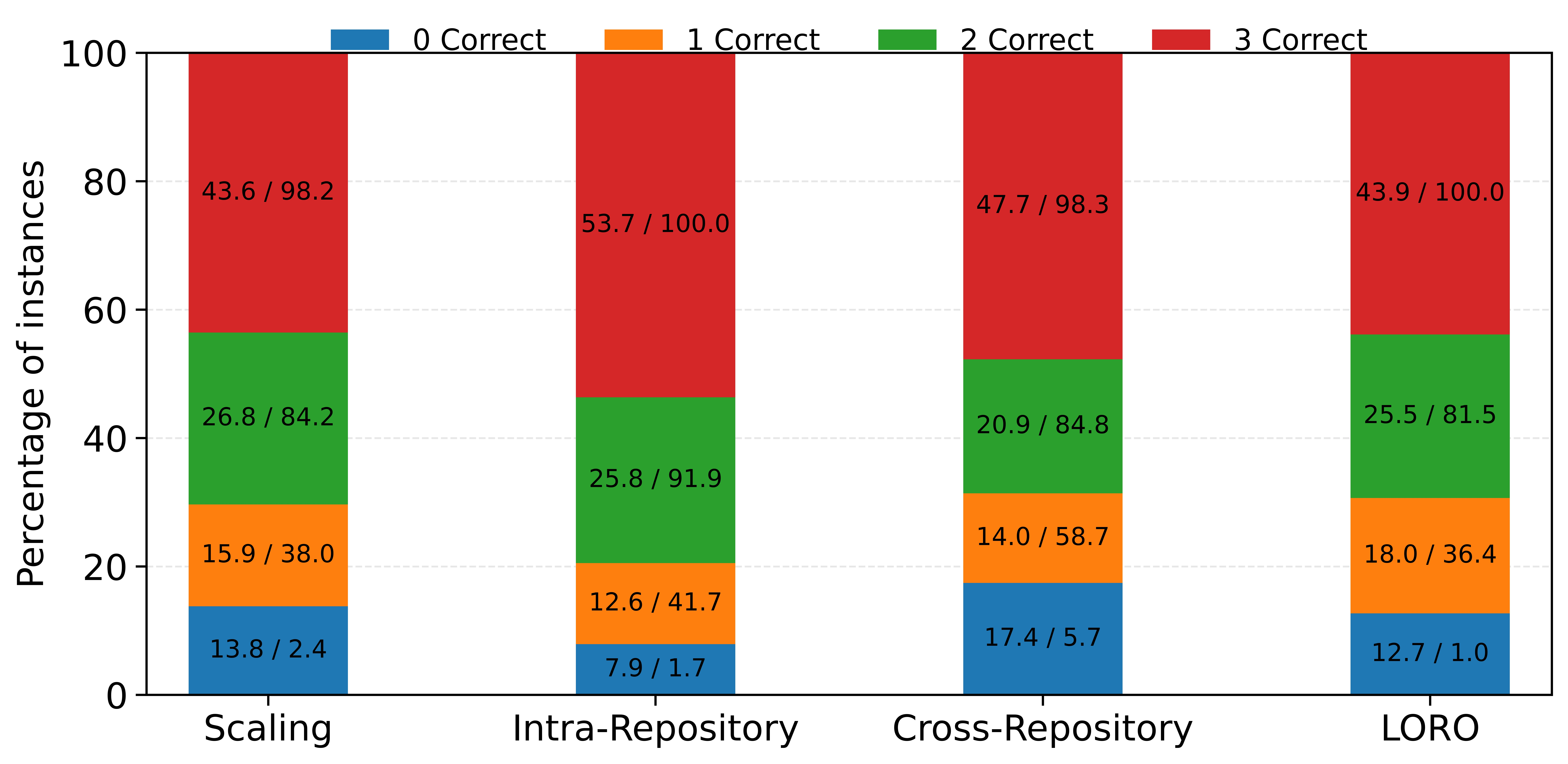}}
    \caption{Distribution of instances by the number of correctly classified instances by the base models and corresponding ensemble accuracy across the four experimental scenarios.}
    \label{fig:rq4_ensemble_correct_base_models_stacked_bar}
\end{figure}

To assess whether this difference in contribution is tied to distinct error patterns across the models, we grouped the samples by how many base models predicted them correctly (~\figref{rq4_ensemble_correct_base_models_stacked_bar}). When all three models are correct, the ensemble is also correct in 98.2–100.0\% of cases. The value of combining the models becomes clearer, though, when the base models disagree: when exactly two base models predict correctly, the ensemble still gets it right 81.5–91.9\% of the time. More notably, even when only one base model is correct, the ensemble still makes the right call 36.4–58.7\% of the time. This shows that the meta-learner doesn't simply follow a single base model but can draw on the combined outputs to resolve cases where the models disagree. Even in samples where none of the base models is correct, the ensemble still succeeds 1.0–5.7\% of the time. The share of samples where none of the base models gets it right also increases from 7.9\% in Intra-Repository to 17.4\% in Cross-Repository. This pattern suggests that the base models disagree more under repository shift, and the ensemble can turn part of that disagreement into a better final decision.

\begin{table}
    \caption{Macro-F1 changes relative to the full ensemble after removing individual components across different repository shift scenarios for RQ4.}
    \centering
    \makebox[\linewidth][c]{
    \begin{tabular}{lccc}
        \hline
        \textbf{Setting} &
        \textbf{$-$Gemini} &
        \textbf{$-$RoBERTa} &
        \textbf{$-$SetFit} \\
        \hline

        FLM-Scaling  & $-0.8$ & $-1.2$ & $-1.0$ \\
        Intra-Repo   & $-0.1$ & $-3.7$ & $-1.0$ \\
        Cross-Repo   & $\mathbf{-5.2}$ & $-2.9$ & $-1.4$ \\
        LORO         & $-2.6$ & $-2.0$ & $-0.3$ \\
        \hline

        \textbf{Mean $\Delta$F1} &
        \textbf{$-2.20$} &
        \textbf{$-2.46$} &
        \textbf{$-0.93$} \\
        \hline

    \end{tabular}
    }
\label{tab:rq4_ablation}
\end{table}

\subsubsection{SHAP analysis}
\begin{figure}[t]
    \centerline{\includegraphics[width=2in,height=1in]{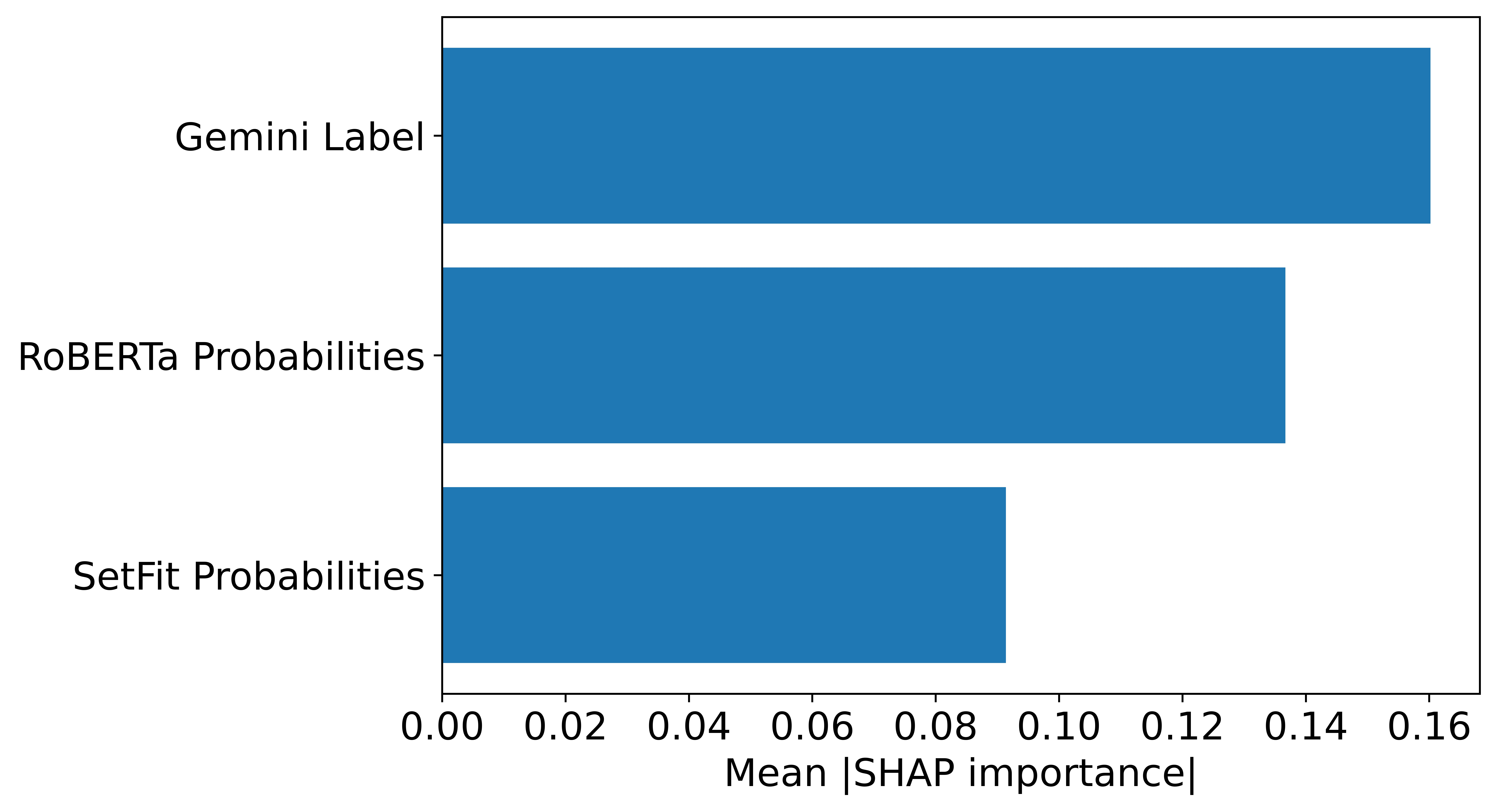}}
    \caption{SHAP importance of the meta-learner inputs grouped by the ensemble components.}
    \label{fig:rq4_grouped_bar}
\end{figure}

To examine the mechanism behind the model ensembling process, we computed the importance of the meta-learner's inputs using SHAP (~\figref{rq4_grouped_bar}). The Gemini signal accounts for the largest share of aggregate importance (41.3\%), followed by RoBERTa (35.2\%) and SetFit (23.5\%). Although Gemini's signal is the single most important source, 58.7\% of the SHAP importance comes from RoBERTa and SetFit combined. This shows that the meta-learner does not rely on a single source but draws on information from all three models. At the feature level, Gemini-Feature is the single most important feature (20.2\%), while the class-level analysis shows that signals tied to different models and classes also play a role in the decision. For instance, in predicting Question, besides RoBERTa-Question, the RoBERTa-Feature and Gemini-Feature signals are also notably important. These results indicate that the meta-learner does not simply follow one model's output but combines statistical and semantic signals from the different models. Further details of the SHAP analyses are provided in the replication package to respect the page limit.

Overall, SHAP offers a complementary lens on the findings of the two previous analyses. Ablation analysis showed that removing any model hurts performance; error complementarity showed that the models behave differently on some samples; SHAP analysis showed that the meta-learner genuinely draws on these different signals to shape its final decision.

\subsubsection{Meta-Learner Comparison}
To select the best meta-learner, we compared MLP, Random Forest, XGBoost, and Logistic Regression. MLP was never worse than the best observed performance in any setting and tied for the best F1 in four scenarios. MLP and Logistic Regression had the same average F1 of 0.74, whereas Random Forest and XGBoost performed worse, particularly under repository shift. Based on this, MLP was selected for the main experiments. The full comparison of meta-learners is provided in the replication package to respect the page limit.

\begin{answerbox}
\textbf{Answer to RQ4}: The ensemble's robustness doesn't rely on a single model. Instead, the base models contribute differently depending on the scenario, and the meta-learner integrates signals from all three. Using diverse models enhances the ensemble's ability to handle cases where only certain base models succeed.
\end{answerbox}

%% file: sections/discussion.tex
\section{Discussion and Future Work}
\label{sec:discussion}
This study finds that a key challenge in enhancing GitHub issue classification is the model's capability to transfer learned patterns across different repositories, known as repository shift. This variation differs among repositories and classes, suggesting that linguistic and labeling patterns are somewhat linked to the specific context of each repository. In particular, the Question class is more sensitive than the Feature class, suggesting that certain types of issues are harder to transfer across repositories.
Our results also show that increasing the amount of data does not, on its own, solve this problem. Even models trained on far more data still experience a performance drop when the repository changes. LLMs, despite performing well in some categories, are not a general solution to repository generalization. In addition, semantic summarization reduced performance in some cases, suggesting that subtle, context-dependent information may be lost during the abstraction process.

By contrast, combining heterogeneous models helps offset part of this drop. The error analysis shows that RoBERTa, SetFit, and Gemini don't behave the same way across samples, and their disagreement grows especially under repository shift. So the ensemble's advantage doesn't just come from using more models. It comes from the models compensating for each other's errors. In many cases where the base models disagree, the meta-learner still reaches the right decision, even when only one of the base models produced the correct answer. This shows that the ensemble isn't simply a more elaborate way of picking the best model. It can treat disagreement among models as useful information. This matters even more under repository shift, since the number of samples where all the base models fail goes up, while the differences in the models' error patterns create more opportunities to combine information. The SHAP results also show that the meta-learner draws on signals from multiple models rather than leaning on any single one.

That said, the ensemble does not eliminate repository shift entirely. Even the best ensemble still performs worse on Cross-Repository and LORO than on Intra-Repository, and the improvement isn't consistent across all classes and conditions. 
At the same time, the persistence of a performance gap suggests that future work could move toward explicit domain adaptation, limited and targeted use of data from the target repository, retrieval of local context, or dynamic weighting across models.

%% file: sections/threats.tex
\section{Threats to Validity}
\label{sec:threats}

\textbf{Construct Validity.}
To minimize subjectivity in selecting similar repositories and mapping labels, two software experts independently performed the process and then reached agreement through discussion.
\textbf{Internal Validity.}
We use five-fold cross-validation and consistent experimental procedures across scenarios. The source code, data, configurations, and results are provided in the replication package to facilitate independent verification. LLM temperature is set to zero, and predictions are reused across experiments to reduce variability from repeated calls.
\textbf{External Validity.}
We use the established NLBSE'24 benchmark, which has been used in prior studies~\cite{nlbse24,Colavito} and supports evaluation across all scenarios considered in this study. Nevertheless, our findings may not generalize to other repositories or issue categories.
\textbf{Conclusion Validity.}
We report results averaged across five folds and use paired stratified bootstrap confidence intervals. We further complement aggregate results with repository- and class-level analyses.

%% file: sections/conclusion.tex
\section{Conclusion}
\label{sec:conclusion}

This paper presented a systematic study of GitHub issue classification under repository shift. We evaluated fine-tuned classifiers, training-data scaling, LLM prompting, and heterogeneous ensembles across different practical scenarios.
Our results show that repository shift remains a substantial challenge that is not consistently addressed by data scaling or LLM prompting. In contrast, heterogeneous ensembles partially mitigate this effect by combining complementary signals from fine-tuned models and LLMs. Our analyses further show that no single ensemble component is sufficient across all scenarios.

\section*{Data Availability}
\label{sec:data_availability}
Our replication package~\cite{replication_package} provides the source code, datasets, configurations, hyperparameters, and other materials necessary to reproduce the experiments and results reported in this paper.